\documentclass[12pt,onecolumn]{IEEEtran}

\usepackage{mathrsfs} 
\usepackage{amssymb}
\usepackage{graphicx}
\usepackage{amsmath}
\usepackage[colorlinks,linkcolor=blue,citecolor=red,linktocpage=true]{hyperref}

\usepackage[pagewise]{lineno}

\newcommand{\Tr}{\textrm{\rm Tr}}
\newcommand{\N}{\textrm{\rm N}}
\newcommand{\Ord}{\textrm{\rm Ord}}

\newcommand{\CLI}{\mathscr{C}}

\usepackage{cite}

\begin {document}

\def\bbbr{{\rm I\!R}} 

\def\bbbf{{\rm I\!F}}

\def\bbbz{{\mathchoice {\hbox{$\sf\textstyle Z\kern-0.4em Z$}}
{\hbox{$\sf\textstyle Z\kern-0.4em Z$}}
{\hbox{$\sf\scriptstyle Z\kern-0.3em Z$}}
{\hbox{$\sf\scriptscriptstyle Z\kern-0.2em Z$}}}}

\newtheorem{definition}{Definition}
\newtheorem{proposition}{Proposition}
\newtheorem{theorem}{Theorem}
\newtheorem{lemma}{Lemma}
\newtheorem{corollary}{Corollary}
\newtheorem{remark}{Remark}
\newtheorem{example}{Example}


\title{A family of two-weight irreducible cyclic codes which are symbol-pair MDS}

\author{
Emre Güday\thanks{E. Güday is with Mathematics, Bilecik Seyh Edebali University, 11000 Bilecik, Turkiye (e-mail: emre.guday@bilecik.edu.tr).} and Gerardo Vega\thanks{G. Vega is with the Direcci\'on General de C\'omputo y de Tecnolog\'{\i}as de Informaci\'on y Comunicaci\'on, Uni\-ver\-si\-dad Nacional Aut\'onoma de M\'exico, 04510 Ciudad de M\'exico, MEXICO (e-mail: gerardov@unam.mx).}\thanks{Manuscript partially supported by PAPIIT-UNAM IN116626.}}
\maketitle


\begin{abstract} 
A $b$-symbol read channel is a coding-theory model in which a low-resolution reader captures overlapping blocks of $b$ consecutive symbols rather than isolated single symbols, generalizing the symbol-pair channel ($b = 2$) and reducing to the classical Hamming channel ($b = 1$). While the classical Hamming weight distributions and complete weight distributions of cyclic codes are invariant, the same does not hold for $b$-symbol Hamming weight distributions, making their computation significantly more complex. Up to a new value $\mu(b)$ and the value distribution of a new function $\mu_{(i)}(b)$, the $b$-symbol weight distributions of all two-weight semiprimitive irreducible cyclic codes were presented recently. 

In this paper, we present several results. First, we consider certain irreducible cyclic codes and show that the value distribution of the function $\mu_{(i)}(2)$ is invariant for these codes. Then, we focus on a specific family of two-weight semiprimitive irreducible cyclic codes and apply this invariance to determine their symbol-pair Hamming weight distributions in terms of simple algebraic expressions, showing that these distributions
are also invariant. As an even more interesting result, we will show that within the codes studied here, there exists a family of symbol-pair MDS codes whose distributions are completely determined, showing that these distributions are also invariant. Finally, up to Gaussian periods, we provide an alternative method for determining the symbol-pair weight distributions of irreducible cyclic codes outside the family of two-weight semiprimitive irreducible codes whose value distribution of $\mu_{(i)}(2)$ is invariant. 
\end{abstract}

\noindent
{\it Keywords:} 
$b$-symbol error, symbol-pair MDS codes, symbol-pair Hamming weight distribution, two-weight semiprimitive irreducible cyclic codes, Gaussian periods.

\section{Introduction}\label{intro}
A $b$-symbol read channel is a coding-theory channel model in which data can be written with very high resolution (individual symbols are distinct and closely packed), but the reading device (like a magnetic read head or sensor) has a lower resolution. Consequently, the reader cannot isolate individual symbols independently; instead, each read operation captures an overlapping blocks (tuples) of $b$ consecutive symbols at each step (see, for example, \cite{Kurz}). It generalizes the symbol-pair read channel ($b = 2$) of Cassuto and Blaum \cite{Cassuto} to arbitrary block sizes $b \ge 1$, which reduces to the classical Hamming channel when $b = 1$. Several constructions of $b$-symbol codes, and particularly symbol-pair codes, with good parameters were presented in \cite{Dinh1,Dinh2,Dinh3,Sun}, while efficient decoding algorithms were proposed in \cite{Yaakobi1,Yaakobi2}.

Determining the Hamming and complete weight distributions of linear codes—particularly irreducible cyclic codes—is an active research topic (see, for example, \cite{Ding3,Zhang,Shi2}). Consequently, for $b$-symbol codes, it is natural to investigate their $b$-symbol Hamming weight distribution. In that vein, the symbol-pair distance distribution of a class of repeated-root cyclic codes is studied in \cite{Sun2}, while the weight distribution of symbol-pair MDS and simplex codes is determined in \cite{Ma2}. Up to a new value $\mu(b)$ and the value distribution of a new function $\mu_{(i)}(b)$, the $b$-symbol Hamming weight distributions of all two-weight semiprimitive irreducible cyclic codes is presented in \cite{Zhu,Vega3}.

It is well known that the Hamming and complete weight distributions are invariant; however, $b$-symbol Hamming weight distributions are not, in general, invariant. For example, if $r$ is a positive integer, $\mathbb{F}_q$ denotes a finite field, $\gamma$ is a primitive element of $\mathbb{F}_{q^r}$, and $\Tr_{\mathbb{F}_{q^r}/\mathbb{F}_{q}}$ denotes the trace map from $\mathbb{F}_{q^r}$ to $\mathbb{F}_{q}$, then the set

\[\{(\mbox{\Tr}_{\mathbb{F}_{5^4}/\mathbb{F}_{5}}(a \gamma^{2i}))_{i=0}^{312-1} \: | \: a \in \mathbb{F}_{5^4} \} \; ,\]


\noindent
is a $[312,4]$ two-weight irreducible cyclic code over $\mathbb{F}_{5}$ whose Hamming weight enumerator is

$$1+312\left[T^{240}+T^{260}\right] \; ,$$

\noindent
while its symbol-pair Hamming weight enumerator is

\begin{equation}\label{eqnoiv1}
1+312\left[T^{296}+T^{304}\right] \; ,
\end{equation}

\noindent
if $\mathbb{F}_{5^4}=\mathbb{F}_{5}(\gamma)$ with $\gamma^4+\gamma^2+2\gamma+2=0$, and

\begin{equation}\label{eqnoiv2}
1+624T^{300} \; ,
\end{equation}

\noindent
if $\mathbb{F}_{5^4}=\mathbb{F}_{5}(\gamma)$ with $\gamma^4+\gamma^2+2\gamma+3=0$.

It is also well known that determining the Hamming and complete weight distributions of an irreducible cyclic code is notoriously difficult in general \cite{Ding3}; however, our previous example suggests that determining the $b$-symbol Hamming weight distribution is even harder. More importantly, this example also shows that, unlike the classical minimum distance of a code, the symbol-pair minimum distance is not an invariant.

In this paper, we present several results. First, we consider certain irreducible cyclic codes and show that the value distribution of the function $\mu_{(i)}(2)$ is invariant for them. Second, we focus on a specific family of two-weight semiprimitive irreducible cyclic codes and use this invariance to show, for instance, that whenever $N = q + 1$ and $n = \frac{q^4 - 1}{N}$, then the set
\[
\bigl\{ (\operatorname{Tr}_{\mathbb{F}_{q^4}/\mathbb{F}_{q}}(a \gamma^{Ni}))_{i=0}^{n-1} \bigm| a \in \mathbb{F}_{q^4} \bigr\},
\]
is an $[n,4]$ two-weight irreducible cyclic code over $\mathbb{F}_{q}$ whose Hamming weight enumerator is 

$$1+n\left[qT^{n-(q^2-1)}+T^{n-(q-1)}\right] \; ,$$

\noindent
while its symbol-pair Hamming weight enumerator is invariant and given by

$$1+\frac{q^4-1}{2}\left[T^{n-2(q-1)}+T^{n}\right]\;,$$

\noindent
if $q$ is odd, and 

$$1+n\left[\frac{q}{2}T^{n-2(q-1)}+T^{n-(q-1)}+\frac{q}{2}T^{n}\right]\;,$$

\noindent
if $q$ is even. 

It is worth noting that, unlike \cite[Theorem 3.1 and Corollary 3.1]{Zhu} and \cite[Theorem 3]{Vega3}, the previous symbol-pair Hamming weight enumerators exhibit a particular simplicity because the algebraic expressions defining them involve neither the value $\mu(2)$ nor the function $\mu_{(i)}(2)$. In addition to this simplicity, and as an even more interesting result, we will show that within the codes studied here, there exists a family of symbol-pair MDS codes whose distributions are completely determined, showing that these distributions are also invariant.

Since not all symbol-pair codes for which the value distribution of $\mu_{(i)}(2)$ is invariant belong to the family of two-weight semiprimitive irreducible cyclic codes, as a final result we determine the symbol-pair Hamming distributions of the remaining codes in this class in terms of Gaussian periods.

This paper is organized as follows. Section~\ref{secdos} establishes the notation and recalls basic definitions and known results needed in the sequel. Section~\ref{sectres} provides several preliminary results. In Section~\ref{seccuatro}, we apply these results to certain irreducible cyclic codes, proving that the value distribution of $\mu_{(i)}(2)$ is invariant for this class of codes. We then focus, in Section~\ref{seccinco}, on a family of two-weight semiprimitive irreducible cyclic codes and use this invariance to determine their symbol-pair Hamming weight distributions in terms of simple algebraic expressions. It is also shown that some of the codes studied in this section form a family of symbol-pair MDS codes. Furthermore, in Section~\ref{secseis}, we present an alternative approach based on Gaussian periods to determine the symbol-pair weight distributions of irreducible cyclic codes outside the two-weight semiprimitive irreducible family when the value distribution of $\mu_{(i)}(2)$ is invariant. Finally, Section~\ref{conclusiones} concludes the paper.

\section{Notation, definitions and known results}\label{secdos}
Unless otherwise specified, throughout this work we will use the following:

\medskip       
\noindent
{\bf Notation.} For integers $v$ and $w$, with $\gcd(v,w)=1$, $\Ord_v(w)$ will denote the {\em multiplicative order} of $w$ modulo $v$. By using $p$, $t$, $q$, $R$, $r$, and $\Delta$, we will denote positive integers such that $p$ is a prime number, $q=p^t$, $R\geq 2$, $r=2R$, and $\Delta=\frac{q^r-1}{q-1}$. We will denote the {\em trace map} and the {\em norm map} from $\mathbb{F}_{q^r}$ to $\mathbb{F}_{q^R}$ by $\Tr_{\mathbb{F}_{q^r}/\mathbb{F}_{q^R}}$ and $\N_{\mathbb{F}_{q^r}/\mathbb{F}_{q^R}}$, respectively (see, for example, \cite[Definitions 2.22 and 2.27]{Lidl}). From now on, $\gamma$ denotes a fixed primitive element of $\mathbb{F}_{q^r}$, and we fix $g = \gamma^{\Delta}$ as a primitive element of $\mathbb{F}_q$. Here, $n$ and $N$ denote two positive integers such that $nN=q^r - 1$. Let $u$ be an integer such that $u \mid (q^r-1)$. For $i=0,1,\cdots,u-1$, we define ${\cal C}_i^{(u,q^r)}:=\gamma^i \langle \gamma^u \rangle$, where $\langle \gamma^u \rangle$ denotes the subgroup of $\mathbb{F}_{q^r}^*$ generated by $\gamma^u$. The cosets ${\cal C}_i^{(u,q^r)}$ are called the {\em cyclotomic classes} of order $u$ in $\mathbb{F}_{q^r}$. For an integer $u$, such that $\gcd(p,u)=1$, $p$ is said to be {\em semiprimitive modulo} $u$ if there exists a positive integer $d$ such that $u \mid (p^d+1)$. For any $z\in \bbbr$, $\lceil z \rceil$ denotes the smallest integer greater than or equal to $z$ and $\lfloor z \rfloor$ denotes the largest integer less than or equal to $z$.

\subsection{Cyclic codes}
An $[n,l]$ linear code, $\CLI$, over $\bbbf_q$ is an $l$-dimensional subspace of $\bbbf_q^n$. In this context, the vectors of $\CLI$ are called {\em codewords}. Let $A_i$ be the number of codewords with Hamming weight $i$ in $\CLI$ (recall that the {\em Hamming weight} of a codeword $c$ is the number of nonzero coordinates in $c$). Then, the sequence $A_1$, $A_2$, $\ldots$, $A_n$ is called the {\em Hamming weight distribution} of the linear code $\CLI$, and the polynomial $1+A_1T+\ldots+A_nT^n$ is called its {\em Hamming weight enumerator}. An $M$-{\em weight} code is a code such that the cardinality of the set of nonzero weights is $M$. That is, $M=|\{i:A_i\neq0,i=1,2,3,\ldots,n\}|$. A linear code $\CLI$ of length $n$ is {\em cyclic} if $(c_0,c_1,$ $\ldots,$ $c_{n-1})\in \CLI$ implies $(c_{n-1},c_0,c_1,$ $\ldots,c_{n-2})\in \CLI$. As usual, we assume that the length $n$ is relatively prime to $q$.

By identifying any vector $(c_0,c_1,\ldots,c_{n-1})\in \bbbf_q^n$ with the polynomial $c_0+c_1x+\ldots+c_{n-1}x^{n-1}\in \bbbf_q[x],$ it follows that any linear code $\CLI$ of length $n$ over $\bbbf_q$ corresponds to a subset of the residue class ring $\bbbf_q[x]/\langle x^n-1\rangle$. Moreover, it is well known that the linear code $\CLI$ is cyclic if and only if the corresponding subset is an ideal of $\bbbf_q[x]/\langle x^n-1\rangle$ (see, for example, \cite[Theorem 9.36]{Lidl}).

Note that every ideal of $\bbbf_q[x]/\langle x^n-1\rangle$ is principal. Thus, if $\CLI$ is a cyclic code of length $n$ over $\bbbf_q$, then $\CLI=\langle g(x)\rangle,$ where $g(x)$ is a monic polynomial such that $g(x)\mid (x^n-1)$. This polynomial is unique, and it is called the {\em generator polynomial} of $\CLI$ (\cite[Theorem 1, p. 190]{MacWilliams}). On the other hand, the polynomial $h(x)=(x^n-1)/g(x)$ is referred to as the {\em parity check polynomial} of $\CLI$. A cyclic code over $\bbbf_q$ is called {\em irreducible} ({\em reducible}) if its parity check polynomial is irreducible (reducible) over $\bbbf_q$.

The following gives an explicit description of an irreducible cyclic code of length $n$ over $\mathbb{F}_q$.

\begin{definition}\label{defcero} 
With our notation, let $\Tr_{\mathbb{F}_{q^r}/\mathbb{F}_{q}}$ be the trace map from $\mathbb{F}_{q^r}$ to $\mathbb{F}_{q}$. Then the set 

$$\CLI_{N}:= \{\mathbf{c}_{N}(a) \:|\: a \in \bbbf_{q^r} \}\;,$$

\noindent
where

$$\mathbf{c}_{N}(a):=(\Tr_{\bbbf_{q^r}/\bbbf_q}(a\gamma^{N k}))_{k=0}^{n-1}\;,$$

\noindent
is called an {\em irreducible cyclic code} over $\mathbb{F}_q$ of length $n=\frac{q^r-1}{N}$ and dimension $\Ord_n(q)$, while the vector $\mathbf{c}_{N}(a)$ is called a {\em codeword}.
\end{definition} 

An important kind of irreducible cyclic codes are the so-called {\em semiprimitive irreducible cyclic codes}:

\begin{definition}\label{defsemi}
\cite[Definition 4]{Vega1} Suppose that $r=\Ord_n(q)$ and fix $u=\gcd(\Delta,N)$. Then, any $[n,r]$ irreducible cyclic code over $\mathbb{F}_{q}$ is {\em semiprimitive} if $u \geq 2$ and the prime $p$ is semiprimitive modulo $u$.
\end{definition}

Apart from a few exceptional codes, it is well known that all two-weight irreducible cyclic codes are semiprimitive. In fact, it is conjectured in \cite{Schmidt} that the number of these exceptional codes is eleven.

\subsection{$b$-symbol codes}

Denote by $w_H(\cdot)$ the usual Hamming weight function. For $1\leq b<n$, let the Boolean function $\bar{\cal Z}:\bbbf_{q}^b \to \{0,1\}$ be defined by $\bar{\cal Z}(v)=0$ iff $v$ is the zero vector in $\bbbf_{q}^b$. The $b$-{\em symbol Hamming weight}, $w_b(\mathbf{x})$, of $\mathbf{x}=(x_0,\cdots,x_{n-1}) \in \bbbf_{q}^n$ is defined as

$$w_b(\mathbf{x})\!:=\!w_H(\bar{\cal Z}(x_0,\cdots,x_{b-1}),\bar{\cal Z}(x_1,\cdots,x_{b}),\cdots,\bar{\cal Z}(x_{n-1},\cdots,x_{b+n-2 \!\!\!\!\!\pmod{n}}))\:.$$

\noindent
When $b=1$, $w_1(\mathbf{x})$ is exactly the Hamming weight of $\mathbf{x}$, that is $w_1(\mathbf{x})=w_H(\mathbf{x})$. For any $\mathbf{x}, \mathbf{y} \in \bbbf_{q}^n$, we define the $b$-{\em symbol distance} ($b$-distance for short) between $\mathbf{x}$ and $\mathbf{y}$, $d_b(\mathbf{x},\mathbf{y})$, as $d_b(\mathbf{x},\mathbf{y}):=w_b(\mathbf{x}-\mathbf{y})$, and for a code $\CLI$ (linear or not) over $\bbbf_{q}$ of length $n$, the $b$-{\em symbol minimum Hamming distance}, $d_b(\CLI)$, of $\CLI$ is defined as $d_b(\CLI):=\mbox{min } d_b(\mathbf{x},\mathbf{y})$, with $\mathbf{x},\mathbf{y} \in \CLI$ and $\mathbf{x} \neq \mathbf{y}$. If $b=2$, such a distance is simply called symbol-pair minimum distance. In this context we will say that $\CLI$ is a $b$-{\em symbol code} with parameters $(n,M,d_b(\CLI))_q$, where $M=|\CLI|$. If $\CLI$ is an $(n,M,d_b(\CLI))_q$ $b$-symbol code, with $b\leq d_b(\CLI)\leq n$, then Ding et al. \cite{BDing} established the Singleton-type bound $M\leq q^{n-d_b(\CLI)+b}$. Therefore, an $(n,M,d_b(\CLI))_q$ $b$-symbol code $\CLI$ with $M=q^{n-d_b(\CLI)+b}$ is called a {\em maximum distance separable} (MDS for short) $b$-symbol code.

Let $A_i^{(b)}$ denote the number of codewords with $b$-symbol Hamming weight $i$ in $\CLI$. The $b$-{\em symbol Hamming weight enumerator} of $\CLI$ is defined by

$$1+A_1^{(b)}T+A_2^{(b)}T^2+\cdots+A_n^{(b)}T^n\;,$$

\noindent
while the sequence $A_1^{(b)}, A_2^{(b)}, \ldots, A_n^{(b)}$ is called its $b$-{\em symbol Hamming weight distribution}. Note that if $b=1$, then the $b$-symbol Hamming weight enumerator of $\CLI$ is its ordinary Hamming weight enumerator. On the other hand, if $b=2$, this weight enumerator is called the {\em symbol-pair Hamming weight enumerator}.

The following definitions are either taken from or similar to those in \cite{Zhu}.

\begin{definition}\label{defuno} 
\cite[Definition 2.1]{Zhu} Let $b$ be an integer, with $2\leq b\leq r$. Let ${\cal P}(b)$ be the subset of cardinality $(q^b-1)/(q-1)$ in $\mathbb{F}_{q^r}^*$ defined as

$${\cal P}(b):=\bigcup_{j=1}^{b-1} \{\gamma^{(j-1)N}+x_1\gamma^{jN}+\cdots+x_{b-j}\gamma^{(b-1)N} : x_1,\cdots,x_{b-j} \in \mathbb{F}_q \} \cup \{\gamma^{(b-1)N}\} \;.$$
\end{definition} 

\begin{definition}\label{defunobis} 
\cite[Definition 2.2]{Zhu} For $2\leq b\leq r$, let

$$\mu(b):=|\{ x \in {\cal P}(b) : \mbox{ $x$ is a square in $\mathbb{F}_{q^r}^*$ }\}| \;.$$
\end{definition} 

As a generalization of the value $\mu(b)$, we will need the following:

\begin{definition}\label{defdos} 
\cite[Definition 4]{Vega3} Let $n$ and $N$ be positive integers such that $nN=q^r-1$. Let $b$ be as in Definition \ref{defuno} and fix $u=\gcd(\Delta,N)$. For $0\leq i < u$, we define the integer function $\mu_{(i)}(b)$ as

$$\mu_{(i)}(b):=|\{ x \in {\cal P}(b) : x \in {\cal C}_i^{(u,q^r)} \}| \;.$$
\end{definition} 

\begin{remark}\label{rmuno} 
If $q$ is odd and since ${\cal C}_0^{(2,q^r)}=\{ x\in \mathbb{F}_{q^r}^* : x \mbox{ is a square in } \mathbb{F}_{q^r}^*\}$, note that $\mu_{(i)}(b)$ is indeed a generalization of $\mu(b)$. At this point, however, it is crucial to highlight that—despite the claims in \cite{Zhu}—the values of $\mu(b)$ and $\mu_{(i)}(b)$ are not invariant. For example, if $q=5$, $r=4$, and $N=2$, then $\mu(2)=4$ when $\mathbb{F}_{5^4}=\mathbb{F}_{5}(\gamma)$ with $\gamma^4+\gamma^2+2\gamma+2=0$ (see row 6 of the table in \cite[Example~2.3]{Zhu}), whereas $\mu(2)=3$ when $\mathbb{F}_{5^4}=\mathbb{F}_{5}(\gamma)$ with $\gamma^4+\gamma^2+2\gamma+3=0$. Moreover, by \cite[Theorem~3.1 and Corollary~3.1]{Zhu} and Definition~\ref{defcero}, it is not difficult to see that the symbol-pair Hamming weight enumerator of $\CLI_N$ is given by \eqref{eqnoiv1} in the former case ($\gamma^4+\gamma^2+2\gamma+2=0$), and by \eqref{eqnoiv2} in the latter case ($\gamma^4+\gamma^2+2\gamma+3=0$). 
\end{remark}

As shown in \cite{Zhu}, the set ${\cal P}(b)$ is a key component in determining the $b$-symbol weight distribution of some irreducible cyclic codes. Since we are interested in the symbol-pair Hamming weight distribution of these codes, we set $b=2$, and our set of interest is:

\begin{equation}\label{eqcero}
{\cal P}(2)=\{ 1, \gamma^{N} \} \bigcup_{j=0}^{q-2} \{ 1+g^{j} \gamma^{N} \}\;\;\;\mbox{ and }\;\;\;|{\cal P}(2)|=q+1\;.
\end{equation}

\subsection{Canonical additive character, Gaussian periods, and generalized cyclotomic numbers}

The {\em canonical additive character} of $\bbbf_{q^r}$ is defined as follows:

$$\chi(x):=e^{2\pi \sqrt{-1}\Tr(x)/p}\ , \ \ \ \  \mbox{ for all } x \in \bbbf_{q^r} \ ,$$

\noindent
where ``Tr" denotes the trace mapping from $\bbbf_{q^r}$ to the prime field $\bbbf_p$. Let $u\geq 1$ be any divisor of $q^r-1$. For $i=0,1,\dots,u-1$, the $i$-th {\em Gaussian period} $\eta_i^{(u,q^r)}$ of order $u$ over $\mathbb{F}_{q^r}$ is defined as 

$$\eta_i^{(u,q^r)}:=\displaystyle\sum_{x\in {\cal C}_i^{(u,q^r)}}\chi(x)\;.$$

Let $e$ and $f$ be two positive divisors of $q^r-1$. The generalized cyclotomic numbers of order $(e,f)$ in $\mathbb{F}_{q^r}$ are introduced by Maouche \cite{Maouche} and defined as follows

\begin{equation}\label{eqgcn}
(i,j)^{(e,f,q^r)}:=\mid {\cal C}_i^{(e,q^r)} \cap (1+{\cal C}_j^{(f,q^r)}) \mid\;,
\end{equation}

\noindent
for all $0\leq i\leq e-1$ and $0\leq j\leq f-1$. When $e=f$, the generalized cyclotomic numbers coincide with cyclotomic numbers (see, for example, \cite{Baumert}).

\begin{remark}\label{rmgcn} 
To keep our notation consistent, we observe that the notation for \eqref{eqgcn} is slightly different from that in \cite[p. 212]{Maouche}.
\end{remark}



\subsection{Known results}

By means of the following result, it is possible to obtain the Hamming and the $b$-symbol weight distributions of all two-weight semiprimitive irreducible cyclic codes.

\begin{theorem}\label{teomio1}
\cite[Theorems 2 and 3]{Vega3} Suppose that $r=\Ord_n(q)$ and fix $u=\gcd(\Delta,N)$. Let $\CLI_N$ be as in Definition \ref{defcero}. Assume that $u=1$ or $p$ is semiprimitive modulo $u$. Let $d$ be the smallest positive integer such that $u \mid (p^d+1)$ and let $s=1$ if $u=1$ and $s=(rt)/(2d)$ if $u>1$. Fix

$$W_A=\frac{n q^{r/2-1}}{\Delta}(q^{r/2}-(-1)^{s-1}(u-1))\;,\;\;\;\;W_B=\frac{n q^{r/2-1}}{\Delta}(q^{r/2}-(-1)^s)\;,$$ 

\noindent
and 
 
$$\delta=
\left\{ \begin{array}{cl}
		0\; & \mbox{if $u=1$; or $p=2$; or $p>2$ and $2 \mid s$; or $p>2$, $2 \nmid s$, and $2 \mid \frac{p^d+1}{u}$} \:, \\
		  &  \\
		\frac{u}{2}\; & \mbox{if $p>2$, $2 \nmid s$ and $2 \nmid \frac{p^d+1}{u}$} \:.
			\end{array}
\right .$$

\noindent
For $0 \leq i < u$ and $1 \leq b \leq r$, let 

\begin{equation}\label{eqwb1}
W_i^{(b)} = \frac{(q-1)q^{r/2-b}}{N}\left[|{\cal P}(b)|\left(q^{r/2}-(-1)^s\right)+(-1)^s u\mu_{((\delta-i)\!\!\!\!\!\pmod{u})}(b)\right] \ .
\end{equation}

\noindent
Then, $\CLI_N$ is an $[n,r]$ irreducible cyclic code whose Hamming weight enumerator is 

\begin{equation}\label{eqtres}
1+\frac{q^r-1}{u}T^{W_A}+\frac{(q^r-1)(u-1)}{u}T^{W_B} \; ,
\end{equation}

\noindent
while its $b$-symbol Hamming weight enumerator is

\begin{equation}\label{eqwb2}
1+\frac{q^r-1}{u}\sum_{i=0}^{u-1}T^{W_i^{(b)}}\;.
\end{equation}
\end{theorem}

Note that in order to obtain the $b$-symbol weights $W_i^{(b)}$ in \eqref{eqwb1}, it is necessary to determine the value distribution of the function $\mu_{(i)}(b)$.

\section{Preliminary results}\label{sectres}

In this section, we present the preliminary results that enable us to achieve our goals. To begin with, the following result shows that the generalized cyclotomic numbers $(i,N)^{(u,\Delta,q^r)}$ is nothing more than function $\mu_{(i)}(2)$.

\begin{lemma}\label{lemacero}
Let $n$, $N$, and $u$ be positive integers such that $q^r-1=nN$ and $u=\gcd(\Delta,N)$. Then

$$(0,N)^{(u,\Delta,q^r)}=\mu_{(0)}(2)-2\;,$$

\noindent
and

$$(i,N)^{(u,\Delta,q^r)}=\mu_{(i)}(2)\;,$$    

\noindent
where $1\leq i<u$.
\end{lemma}

\begin{proof}
Note that $1+{\cal C}_N^{(\Delta,q^r)}=\bigcup_{j=0}^{q-2} \{ 1+g^{j} \gamma^{N} \}$. Thus, by \eqref{eqgcn} and Definition \ref{defdos}, and since $1,\gamma^N \in \mathcal{C}_0^{(u,q^r)}$, we have

\begin{align*}
\mu_{(0)}(2)&=\mid\{x\in\mathcal{P}(2)\ :\ x\in\mathcal{C}_0^{(u,q^r)}\}\mid,\\
&=2+\mid \mathcal{C}_0^{(u,q^r)} \cap (1+\mathcal{C}_N^{(\Delta,q^r)}) \mid,\\
&=2+(0,N)^{(u,\Delta,q^r)},
\end{align*}
    
\noindent
and
\begin{align*}
\mu_{(i)}(2)&=\mid\{x\in\mathcal{P}(2)\ :\ x\in\mathcal{C}_i^{(u,q^r)}\}\mid,\\
&=\mid \mathcal{C}_i^{(u,q^r)} \cap (1+\mathcal{C}_N^{(\Delta,q^r)}) \mid,\\
&=(i,N)^{(u,\Delta,q^r)},
\end{align*}

\noindent
where $1\leq i<u$.
\end{proof}

We continue to present preliminary results; however, before doing so, we need to establish the following:

\medskip       
\noindent
{\bf Main assumption.} From now on, unless otherwise specified, we will assume that $b=2$, and that $n$ and $N$ are positive integers such that $q^r-1=nN$ and $\gcd(\Delta,N)=\frac{q^R-1}{q-1}$. In this context, we fix $u:=\gcd(\Delta,N)$ and $\theta:=\gamma^{N}$. Thus, $N=uy$ for some odd divisor $y$ of $q-1$. Additionally, note that $\N_{\mathbb{F}_{q^r}/\mathbb{F}_{q^R}}(\theta)=\theta^{q^R+1}=\gamma^{N(q^R+1)}=\gamma^{\Delta y}=g^y$.

\subsection{Some properties of $\theta$}

\begin{lemma}\label{lemauno}
With our notation, let $\tau=\Tr_{\mathbb{F}_{r}/\mathbb{F}_{q^R}}(\theta)=\theta+\theta^{q^R}$, then $\tau \in \mathbb{F}_{q^R}^* \setminus \mathbb{F}_q^*$. Therefore if $a,c,a',c' \in \mathbb{F}_{q}$, then $a+c\tau=a'+c'\tau$ iff $a=a'$ and $c=c'$.
\end{lemma}

\begin{proof}
If $p(x)=(x-\theta)(x-\theta^{q^R})$, then

\begin{eqnarray}
p(x) &=& x^2-\Tr_{\mathbb{F}_{q^r}/\mathbb{F}_{q^R}}(\theta)x+\N_{\mathbb{F}_{q^r}/\mathbb{F}_{q^R}}(\theta)\;, \nonumber \\ 
&=& x^2-\tau x + g^y\;. \nonumber 
\end{eqnarray}

\noindent
For the sake of contradiction, assume that $p(x) \in \mathbb{F}_{q}[x]$, then

$$0=p(\theta)^q=(\theta^2)^q-\tau^q \theta^q+g^{yq}=(\theta^q)^2-\tau \theta^q+g^y=p(\theta^q)\;,$$

\noindent
and the second root of $p(x)$ is $\theta^q$; that is $(\theta^q-\theta)(\theta^q-\theta^{q^R})=0$. Now, observe that $\theta^q=\theta$ is impossible because $\Delta \nmid N$, and consequently $\theta = \gamma^N$ is not in $\langle \gamma^{\Delta} \rangle=\mathbb{F}_{q}^*$. On the other hand, if $\theta^{q^R}=\theta^q$, then $1=\theta^{q^R-q}=\gamma^{N(q^R-q)}=\gamma^{\frac{q^R-1}{q-1}(q^R-q)y}$. Since $r=2R$ and $\gamma$ is a primitive element of $\mathbb{F}_{q^r}$, the previous equalities necessarily imply that $q^{2R}-1 \mid \frac{q^R-1}{q-1}(q^R-q)y$, and this in turn implies that $(q^R+1) \mid \frac{q^R-q}{q-1}y$, which is also impossible because $1\leq y \leq q-1$, $R\geq 2$ and $q^R+1 > q^R-q$.

Now, if $c\neq c'$, then $\tau=\frac{a'-a}{c-c'} \in \mathbb{F}_{q}$, which is again a contradiction. Finally, the converse is trivial.  
\end{proof}

\begin{corollary}\label{coruno}
Let $h\in \mathbb{F}_{q}$ and $\tau=\Tr_{\mathbb{F}_{q^r}/\mathbb{F}_{q^R}}(\theta)=\theta+\theta^{q^R}$. Then 

$$\N_{\mathbb{F}_{q^r}/\mathbb{F}_{q^R}}(1+h\theta)=1+h\tau+h^2 g^y\;.$$
\end{corollary}

\begin{proof}
\begin{eqnarray}
\N_{\mathbb{F}_{q^r}/\mathbb{F}_{q^R}}(1+h\theta)&=&(1+h\theta)^{q^R+1}\;, \nonumber \\
&=&(1+h\theta^{q^R})(1+h\theta)\;,  \nonumber \\
&=&1+h\theta+h\theta^{q^R}+h^2\theta^{q^R+1}\;, \nonumber  \\
&=&1+h\tau+h^2 g^y\;, \nonumber
\end{eqnarray}

\noindent
where the last equality holds because $\theta^{q^R+1}=\N_{\mathbb{F}_{q^r}/\mathbb{F}_{q^R}}(\theta)=g^y$.
\end{proof}

\subsection{How the elements of ${\cal P}(2)$ are distributed among the cyclotomic classes ${\cal C}_i^{(u,q^r)}$}

\begin{lemma}\label{lemados}
Let $v \in {\cal C}_j^{(u,q^r)}$ and $w \in {\cal C}_k^{(u,q^r)}$, with $0\leq j,k<u$. Then $j=k$ iff $\N_{\mathbb{F}_{q^r}/\mathbb{F}_{q^R}}(\frac{v}{w})=a$, for some $a \in \mathbb{F}_{q}^*$. 
\end{lemma}

\begin{proof}
Suppose $v=\gamma^{j+l_1u}$ and $w=\gamma^{k+l_2u}$, for integers $l_1$ and $l_2$. If $k=j$, then $\N_{\mathbb{F}_{q^r}/\mathbb{F}_{q^R}}(\frac{v}{w})=\N_{\mathbb{F}_{q^r}/\mathbb{F}_{q^R}}(\gamma^{u(l_1-l_2)})=\N_{\mathbb{F}_{q^r}/\mathbb{F}_{q^R}}(\gamma^{\frac{q^R-1}{q-1}})^{l_1-l_2}=g^{(l_1-l_2)}=a \in \mathbb{F}_{q}^*$. Conversely, if $a'=\N_{\mathbb{F}_{q^r}/\mathbb{F}_{q^R}}(\frac{v}{w})$ for some $a' \in \mathbb{F}_{q}^*$, then

\begin{eqnarray}
a'&=&\N_{\mathbb{F}_{q^r}/\mathbb{F}_{q^R}}(\gamma^{j-k}\gamma^{(l_1-l_2)u})\;, \nonumber \\
&=&\gamma^{(j-k)(q^R+1)}\gamma^{(l_1-l_2)u(q^R+1)}\;,  \nonumber \\
&=&\gamma^{(j-k)(q^R+1)}a\;,  \nonumber
\end{eqnarray}

\noindent
where $a=\gamma^{(l_1-l_2)u(q^R+1)}=\gamma^{(l_1-l_2) \Delta}=g^{l_1-l_2} \in \mathbb{F}_{q}^*$. Hence $\gamma^{(j-k)(q^R+1)} \in \mathbb{F}_{q}^*$ iff $j-k=mu$ for some integer $m$ iff $j \equiv k \pmod{u}$ iff $j=k$, because $0\leq j,k<u$.
\end{proof}

\begin{proposition}\label{propuno}
Let $s=\frac{2q-y-1}{2}-1$ (recall that $y$ is an odd number). By considering the elements in ${\cal P}(2)$ given in \eqref{eqcero}, we have $1, \theta \in {\cal C}_0^{(u,q^r)}$, and $1+g^{j} \theta \notin {\cal C}_0^{(u,q^r)}$ for any $j=0,2,\cdots,q-2$. Furthermore, for $1\leq j,k \leq q-1$, $1+g^{s+j}\theta$ and $1+g^{s+k}\theta$ are in the same coset iff either $k=j$ or $k=q-j$.
\end{proposition}

\begin{proof}
Recalling that $\theta=\gamma^N=\gamma^{uy}$, we trivially have $1, \theta \in \mathcal{C}_0^{(u,q^r)}$.

Suppose for the sake of contradiction that $1+g^{s+j} \theta \in {\cal C}_0^{(N,q^r)}$. Since $\mathcal{C}_0^{(N,q^r)}=\langle \theta \rangle$, we have $1+g^{s+j} \theta=\theta^l$ for some integer $l$, and consequently $\N_{\mathbb{F}_{q^r}/\mathbb{F}_{q^R}}(\theta^l)=a$ for some $a \in \mathbb{F}_{q}^*$. On the other hand, by Corollary \ref{coruno}, $\N_{\mathbb{F}_{q^r}/\mathbb{F}_{q^R}}(1+g^{s+j} \theta)=1+g^{2(s+j)}g+g^{s+j}\tau=a$, which is a contradiction because, by Lemma \ref{lemauno}, $\tau \in \mathbb{F}_{q^R} \setminus \mathbb{F}_q$.

By Lemma \ref{lemados}, $1+g^{s+j}\theta$ and $1+g^{s+k}\theta$ are in the same coset iff

$$\frac{\N_{\mathbb{F}_{q^r}/\mathbb{F}_{q^R}}(1+g^{s+j} \theta)}{\N_{\mathbb{F}_{q^r}/\mathbb{F}_{q^R}}(1+g^{s+k} \theta)}=a\;,$$

\noindent
for some $a \in \mathbb{F}_{q}^*$. However, by Corollary \ref{coruno}, we have

$$1+g^{2(s+j)}g^y+g^{s+j}\tau=a(1+g^{2(s+k)}g^y+g^{s+k}\tau)\;.$$

\noindent
Therefore, by the last part of Lemma \ref{lemauno}, we also have that $1+g^{s+j}\theta$ and $1+g^{s+k}\theta$ are in the same coset iff

$$1+g^{2(s+j)}g^y=a(1+g^{2(s+k)}g^y)\; \mbox{ and }\; a=\frac{g^{s+j}}{g^{s+k}}\;.$$

\noindent
This yields

\begin{eqnarray}
&&1+g^{2(s+j)}g^y=\frac{g^{s+j}}{g^{s+k}}(1+g^{2(s+k)}g^y)\;, \nonumber \\
&&g^{s+k}+g^{s+k}g^{2(s+j)}g^y=g^{s+j}+g^{s+j}g^{2(s+k)}g^y\;,  \nonumber \\
&&(g^{s+k}-g^{s+j})-g^{s+k}g^{s+j}g^y(g^{s+k}-g^{s+j})=0\;,  \nonumber \\
&&(g^{s+k}-g^{s+j})(1-g^{s+k}g^{s+j}g^y)=0\;.  \nonumber
\end{eqnarray}

\noindent
Thus $1+g^{s+j}\theta$ and $1+g^{s+k}\theta$ are in the same coset iff

$$g^{s+k}=g^{s+j}\;\mbox{ or }\; g^{s+k}g^{s+j}=g^{-y}=g^{q+2s}\;,$$

\noindent
which is equivalent to $k=j$ or $k=q-j$. 
\end{proof} 

\section{The value distribution of $\mu_{(i)}(2)$ for some irreducible cyclic codes}\label{seccuatro}

As shown in Corollary 3.1 of \cite{Zhu} and in Theorem \ref{teomio1}, the $b$-symbol weight distribution of certain irreducible cyclic codes is expressed in terms of the value $\mu(b)$ or the value distribution of $\mu_{(i)}(b)$. Unfortunately, obtaining these values is generally not easy. However, as we shall see below under our main assumption, the value distribution of $\mu_{(i)}(2)$ becomes an invariant, which makes it possible to determine the symbol-pair Hamming weight distribution of a family of two-weight semiprimitive irreducible cyclic codes through particular simple algebraic expressions.

\subsection{Under the main assumption, the value distribution of $\mu_{(i)}(2)$ is invariant}

\begin{theorem}\label{conj}
By considering the main assumption, let ${\cal I}=\{0,1,2,\cdots,u-1\}$. Then there exists a subset $\Omega \subset {\cal I}$, and if $q$ is even, there also exists an $m \in {\cal I} \setminus \Omega$ such that $\vert{}\Omega\vert{}=\lfloor \frac{q+1}{2} \rfloor$, and the value distribution of $\mu_{(i)}(2)$ is

\begin{equation}\label{eqDV}
\mu_{(i)}(2)=\left\{ \begin{array}{cl}
		\;2\; & \mbox{ if $i \in \Omega$}\;, \\
\\
		\;1\; & \mbox{ if $q$ is even and $i=m$}\;, \\
\\
		\;0\; & \mbox{ otherwise}\;,
			\end{array}
\right .
\end{equation}

\noindent
where $i \in {\cal I}$.
\end{theorem}

\begin{proof}
Let $s$ be as Proposition \ref{propuno} and note that 

$${\cal P}(2)=\{ 1, \gamma^{N} \} \bigcup_{j=0}^{q-2} \{ 1+g^{j} \gamma^{N} \}=\{ 1, \theta \} \bigcup_{j=1}^{q-1} \{ 1+g^{s+j} \theta \}\;.$$

\noindent
Now, let $\mathcal{T} = \{0, 1, 2, \dots, q\}$ and define the {\em coset function} $\Phi : \mathbb{F}_{q^r}^* \to \mathcal{I}$ given by $\Phi(e) = i$ if and only if $e \in \mathcal{C}_i^{(u, q^r)}$. By the first assertion of Proposition \ref{propuno}, $1, \theta \in {\cal C}_0^{(u,q^r)}$, therefore $\mu_{(0)}(2)=2$. Define $\mathcal{J}:=\{1, 2, \dots, \left\lfloor \frac{q-1}{2} \right\rfloor\} \subset \mathcal{T}$ and let $j, l \in \mathcal{J}$ where $j \neq l$. Also, let $k = q - j \in \mathcal{T}$ and note that $k \notin \mathcal{J}$. Clearly $1+g^{s+j}\theta, 1+g^{s+l}\theta, 1+g^{s+k}\theta \in \mathcal{P}(2)$. Suppose that $\Phi(1+g^{s+j}\theta)=i$ for some $i \in {\cal I}$. Then, trivially $1+g^{s+j}\theta \neq 1+g^{s+k}\theta$, and by Proposition~\ref{propuno}, $i > 0$, $\Phi(1+g^{s+j}\theta)=\Phi(1+g^{s+k}\theta)=i$, and $\Phi(1+g^{s+l}\theta)\neq i$. Therefore, if

\begin{eqnarray}
\omega_1&:=&\left\{ \Phi(1+g^{s+j}\theta) \:|\: j \in \mathcal{J} \right\} \subset \mathcal{I}\;, \nonumber \\
\omega_2&:=&\left\{ \Phi(1+g^{s+k}\theta) \:|\: k=q-j \mbox{ and } j \in \mathcal{J} \right\} \subset \mathcal{I}\;, \nonumber
\end{eqnarray}

\noindent
then $\omega_1=\omega_2$, $0 \notin \omega_1$ and $|\omega_1|=|\mathcal{J}|=\lfloor \frac{q-1}{2} \rfloor$. Furthermore if $\Omega:=\{0\} \cup \omega_1$, then $|\Omega|=1+\lfloor \frac{q-1}{2} \rfloor=\lfloor \frac{q+1}{2} \rfloor$. Thus if $q$ is odd, we have 

$$\mu_{(i)}(2)=\left\{ \begin{array}{cl}
		\;2\; & \mbox{ if $i \in \Omega$}\;, \\
\\
		\;0\; & \mbox{ otherwise}\;.
			\end{array}
\right .$$

\noindent
On the other hand, if $q$ is even, let $j=\frac{q}{2} \notin \mathcal{J}$ and $k = q - j$ (so $k = j$). Assume that $\Phi(1+g^{s+j}\theta)=m$ for some $m \in {\cal I}$. Again, by Proposition \ref{propuno}, we have $m>0$, $1+g^{s+k}\theta = 1+g^{s+j}\theta \in \mathcal{P}(2)$, and $1+g^{s+l}\theta \not\in {\cal C}_m^{(u,q^4)}$ for all $l \in \mathcal{J}$. Therefore, $m \in {\cal I} \setminus \Omega$ and $\mu_{(m)}(2)=1$. That is, in the even case we have

$$\mu_{(i)}(2)=\left\{ \begin{array}{cl}
		\;2\; & \mbox{ if $i \in \Omega$}\;, \\
\\
		\;1\; & \mbox{ if $i=m$}\;, \\
\\
		\;0\; & \mbox{ otherwise}\;.
			\end{array}
\right .$$ 

\end{proof}

\begin{example}\label{ejemuno} For the following numerical examples of Theorem \ref{conj}, recall that if $\mathbb{F}_{q^r}=\mathbb{F}_q(\gamma)$ with $f(\gamma)=0$ and $f(x)$ is a primitive polynomial of degree $r$, then $1+\gamma^a=\gamma^c$ iff $1+\gamma^a \equiv \gamma^c \pmod{f(\gamma)}$ for any integers $a$ and $c$. 

\begin{enumerate}
\item[{\rm (A)}] Let $q=7$, $N=24$, $r=4$, and $\mathbb{F}_{7^4}=\mathbb{F}_7(\gamma)$ with $\gamma^4+\gamma^3+\gamma+3=0$. Then $\Delta=400$, $u=\gcd(\Delta,N)=q+1=8$, $y=3$, $s+1=\frac{2q-y-1}{2}=5$, $\mathcal{I} = \{0, 1, \cdots, 7\}$, $g=\gamma^{400}$, $\theta=\gamma^{24}$, and $\lfloor \frac{q+1}{2} \rfloor=\frac{q+1}{2}=4$. Furthermore, with the help of a computer, we get:


\begin{eqnarray*}
1, \theta &\in& {\cal C}_0^{(q+1,q^4)} \ ,\\
1 + g^5 \theta &=& \gamma^{294} \in {\cal C}_6^{(q+1,q^4)} \ ,\\
1 + g^0 \theta &=& \gamma^{1321} \in {\cal C}_1^{(q+1,q^4)} \ ,\\
1 + g^1 \theta &=& \gamma^{2011} \in {\cal C}_3^{(q+1,q^4)} \ ,\\
1 + g^2 \theta &=& \gamma^{963} \in {\cal C}_3^{(q+1,q^4)} \ ,\\
1 + g^3 \theta &=& \gamma^{1153} \in {\cal C}_1^{(q+1,q^4)} \ ,\\
1 + g^4 \theta &=& \gamma^{1630} \in {\cal C}_6^{(q+1,q^4)} \ .
\end{eqnarray*}

\noindent
Therefore, in accordance with Theorem \ref{conj}, $\mu_{(0)}(2)=2$, $\mu_{(1)}(2)=2$, $\mu_{(2)}(2)=0$, $\mu_{(3)}(2)=2$, $\mu_{(4)}(2)=0$, $\mu_{(5)}(2)=0$, $\mu_{(6)}(2)=2$, and $\mu_{(7)}(2)=0$. Consequently, $\Omega=\{0,1,3,6\}$.

\item[{\rm (B)}] Let $q=8$, $N=63$, $r=4$, $\mathbb{F}_{8}=\mathbb{F}_2(\alpha)$ with $\alpha^3+\alpha+1=0$, and $\mathbb{F}_{8^4}=\mathbb{F}_8(\gamma)$ with $\gamma^4+\gamma^3+\gamma+\alpha=0$. Then $\Delta=585$, $u=\gcd(\Delta,N)=q+1=9$, $y=7$, $s+1=\frac{2q-y-1}{2}=4$, $\mathcal{I} = \{0, 1, \cdots, 8\}$, $g=\gamma^{585}$, $\theta=\gamma^{63}$, and $\lfloor \frac{q+1}{2} \rfloor=\frac{q}{2}=4$. Furthermore, with the help of a computer, we get:


\begin{eqnarray*}
1, \theta &\in& {\cal C}_0^{(q+1,q^4)} \ ,\\
1 + g^4 \theta &=& \gamma^{231} \in {\cal C}_6^{(q+1,q^4)} \ ,\\
1 + g^5 \theta &=& \gamma^{1274} \in {\cal C}_5^{(q+1,q^4)} \ ,\\
1 + g^6 \theta &=& \gamma^{1186} \in {\cal C}_7^{(q+1,q^4)} \ ,\\
1 + g^0 \theta &=& \gamma^{2209} \in {\cal C}_4^{(q+1,q^4)} \ ,\\
1 + g^1 \theta &=& \gamma^{2842} \in {\cal C}_7^{(q+1,q^4)} \ ,\\
1 + g^2 \theta &=& \gamma^{869} \in {\cal C}_5^{(q+1,q^4)} \ ,\\
1 + g^3 \theta &=& \gamma^{222} \in {\cal C}_6^{(q+1,q^4)} \ .
\end{eqnarray*}

\noindent
Therefore, in accordance with Theorem \ref{conj}, $\mu_{(0)}(2)=\mu_{(5)}(2)=\mu_{(6)}(2)=\mu_{(7)}(2)=2$, $\mu_{(4)}(2)=1$, and $\mu_{(i)}(2)=0$, for any $i \in \mathcal{I} \setminus \Omega \cup \{m\}$, where $\Omega=\{0,5,6,7\}$ and $m=4$.


\item[{\rm (C)}] Let $q=3$, $N=13$, $r=6$, and $\mathbb{F}_{3^6}=\mathbb{F}_3(\gamma)$ with $\gamma^6+\gamma+2=0$. Then $\Delta=364$, $u=\gcd(\Delta,N)=N=q^2+q+1=13$, $y=1$ $s+1=\frac{2q-y-1}{2}\equiv 0 \pmod{q-1}$, $\mathcal{I} = \{0, 1, \cdots, 12\}$, $g=\gamma^{364}$, $\theta=\gamma^{13}$, and $\lfloor \frac{q+1}{2} \rfloor=\frac{q+1}{2}=2$. Furthermore, with the help of a computer, we get:

\begin{eqnarray*}
1, \theta &\in& {\cal C}_0^{(q^2+q+1,q^6)} \ ,\\
1 + g^0 \theta &=& \gamma^{680} \in {\cal C}_{4}^{(q^2+q+1,q^6)} \ ,\\
1 + g^1 \theta &=& \gamma^{537} \in {\cal C}_{4}^{(q^2+q+1,q^6)} \ .
\end{eqnarray*}

\noindent
Therefore, in accordance with Theorem \ref{conj}, $\mu_{(0)}(2)=\mu_{(4)}(2)=2$ and $\mu_{(i)}(2)=0$, for any $i \in \mathcal{I} \setminus \Omega$, where $\Omega=\{0,4\}$.
\end{enumerate}
\end{example}

\begin{remark}\label{rmdos} 
From our previous theorem, it is clear that the function $\mu_{(i)}(2)$ can only take the values $0$ and $2$, and if $q$ is even, then it can also take the value $1$. Moreover, observe that under $\mu_{(i)}(2)$, the value of $2$ occur $\lfloor \frac{q+1}{2} \rfloor$ times, $0$ occur $\gcd(\Delta,N)-\lceil \frac{q+1}{2} \rceil$ times while $1$ occurs once when $q$ is even (and does not occur when $q$ is odd). Consequently, it is important to note that under the main assumption, the value distribution of $\mu_{(i)}(2)$ is invariant.
\end{remark}

\section{The symbol-pair Hamming weight distribution of a family of two-weight semiprimitive irreducible cyclic codes}\label{seccinco}

We are now in a position to show that, for the family of two-weight semiprimitive irreducible cyclic codes that satisfy our main assumption ($R=2$ and $\gcd(\Delta,N)=\frac{q^R-1}{q-1}=q+1$), it is possible to determine the symbol-pair Hamming weight distributions for this family through specific, simple algebraic expressions, establishing their invariance at the same time.

\subsection{The symbol-pair Hamming weight distribution for these two-weight semiprimitive irreducible cyclic codes that satisfy the main assumption}

\begin{theorem}\label{teomio2}
With our notation, let $r=4$ (thus $R=2$) and let $n$, $N$, $u$, and $y$ be positive integers such that $q^r-1=nN$, $u=\gcd(\Delta,N)=\frac{q^R-1}{q-1}=q+1$ and $N=uy$. Let $\CLI_N$ be as in Definition \ref{defcero}. Then, $\CLI_N$ is an $[n,r]$ two-weight irreducible cyclic code over $\mathbb{F}_{q}$ whose Hamming weight enumerator is  

\begin{equation}\label{eqU1}
1+ny\left[qT^{n-\frac{q^2-1}{y}}+T^{n-\frac{q-1}{y}}\right] \; ,
\end{equation}

\noindent
while its symbol-pair Hamming weight enumerator is invariant and given by

$$1+\frac{q^4-1}{2}\left[T^{n-2\frac{q-1}{y}}+T^{n}\right]\;,$$

\noindent
if $q$ is odd, and 

$$1+ny\left[\frac{q}{2}T^{n-2\frac{q-1}{y}}+T^{n-\frac{q-1}{y}}+\frac{q}{2}T^{n}\right]\;,$$

\noindent
if $q$ is even. 
\end{theorem}

\begin{proof}
Recall that $N=uy$ for some odd divisor $y$ of $q-1$ (see main assumption). Note that $n=(q^2+1)\frac{q-1}{y}$. Thus $n \nmid q^3-1$, and $\Ord_n(q)=4$; hence, $\CLI_N$ is an $[n,r]$ irreducible cyclic code over $\mathbb{F}_{q}$. Since $q=p^t$, it follows that $d=t$ is the smallest positive integer such that $u \mid (p^d+1)$, and therefore $s=\frac{rt}{2d}=2$. Thus, by Theorem \ref{teomio1}, it is not difficult to see that $\delta=0$, $W_A=n-(q-1)$, $W_B=n-(q^2-1)$, $u-1=q$, and $\frac{q^r-1}{u}=ny$. Consequently, \eqref{eqU1} follows from \eqref{eqtres}.

Let ${\cal I}$ be as in Theorem \ref{conj}. By this theorem, there exist a subset $\Omega \subset {\cal I}$ and, if $q$ is even, an element $m \in {\cal I} \setminus \Omega$ such that the value distribution of $\mu_{(i)}(2)$ is given by \eqref{eqDV}. Thus, since $b=2$ and $\vert{}{\cal P}(2)\vert{}=u$, we have that the weight $W_i^{(2)}$, given by \eqref{eqwb1}, becomes 

$$W_i^{(2)}=\left\{ \begin{array}{cl}
		\;n\; & \mbox{ if $(\delta-i)\!\!\!\!\!\pmod{u} \in \Omega$}\;, \\
\\
		\;n-\frac{q-1}{y}\; & \mbox{ if $q$ is even and $(\delta-i)\!\!\!\!\!\pmod{u}=m$}\;, \\
\\
		\;n-2\frac{q-1}{y}\; & \mbox{ otherwise}\;,
			\end{array}
\right .$$

\noindent
where $i \in {\cal I}$. Consequently, the claimed symbol-pair Hamming weight enumerators follow from \eqref{eqwb2} and the fact that $\vert{}{\cal I}\vert{}=u=q+1$ and $\vert{}\Omega\vert{}=\lfloor \frac{q+1}{2} \rfloor$. Finally, the invariance of these weight enumerators follows from Remark \ref{rmdos}.
\end{proof} 

\begin{example}\label{ejemdos}
The following are some examples of Theorem \ref{teomio2}.

\begin{enumerate}
\item[{\rm (A)}] Let $q=7$ and $N=24$. Then $y=3$ and $n=\frac{q^4-1}{N}=100$. Thus, by Theorem \ref{teomio2} and in accordance with Example \ref{ejemuno} {\rm (A)}, $\CLI_{24}$ is a $[100,4]$ two-weight irreducible cyclic code over $\mathbb{F}_{7}$ whose Hamming weight enumerator is 

$$1+300\left[7T^{84}+T^{98}\right] \; ,$$

\noindent
while its symbol-pair Hamming weight enumerator is invariant and given by

$$1+1200\left[T^{96}+T^{100}\right]\;.$$

 
\item[{\rm (B)}] Let $q=8$ and $N=63$. Then $y=7$ and $n=\frac{q^4-1}{N}=65$. Thus, by Theorem \ref{teomio2} and in accordance with Example \ref{ejemuno} {\rm (B)}, $\CLI_{63}$ is a $[65,4]$ two-weight irreducible cyclic code over $\mathbb{F}_{8}$ whose Hamming weight enumerator is 

$$1+455\left[8T^{56}+T^{64}\right] \; ,$$

\noindent
while its symbol-pair Hamming weight enumerator is invariant and given by

$$1+455\left[4T^{63}+T^{64}+4T^{65}\right]\;.$$
\end{enumerate}
\end{example}

\subsection{A family of two-weight irreducible cyclic codes which are symbol-pair MDS}

Recall that an $(n,M,d_b(\CLI))_q$ $b$-symbol code, $\CLI$, is maximum distance separable (MDS) if $M=q^{n-d_b(\CLI)+b}$. Thus, interestingly, we see that the code in Example \ref{ejemdos} {\rm (B)} is an MDS $b$-symbol code. In fact, what is even more interesting is that such a code belongs to a family of MDS symbol-pair codes described as follows:

\begin{theorem}\label{teomio3}
Suppose that $q$ is even, and let $n$ and $N$ be positive integers such that $q^4-1 = nN$, where $N=q^2-1$. Let $\CLI_N$ be as in Definition \ref{defcero}. Then $\CLI_N$ is an $[n,4]$ two-weight irreducible cyclic code over $\mathbb{F}_{q}$ whose Hamming weight enumerator is given by

$$1+n(q-1)\left[qT^{n-(q+1)}+T^{n-1}\right] \; .$$

\noindent
In addition, $\CLI_N$ is an MDS symbol-pair code whose symbol-pair Hamming weight enumerator is invariant and given by

$$1+n(q-1)\left[\frac{q}{2}T^{n-2}+T^{n-1}+\frac{q}{2}T^{n}\right]\;.$$
\end{theorem}

\begin{proof}
Since $\gcd(q^2+1,q-1)=1$, we confirm that $u=\gcd(\Delta,N)=q+1$ and $N=uy$, with $y=q-1$. Hence, the claimed symbol-pair weight enumerator follow from Theorem~\ref{teomio2}. Finally, the symbol-pair minimum distance of $\CLI_N$ is $d_b(\CLI_N)=n-2$, thus $M=|\CLI_N|=q^4=q^{n-(n-2)+2}=q^{n-d_b(\CLI_N)+b}$, and consequently $\CLI_N$ is an MDS code.
\end{proof} 


\begin{example}\label{ejemtres} 
Let $q=16$ and $N=q^2-1=255$. Then $n=\frac{q^4-1}{N}=257$ and $\CLI_N$ is an $[n,4]$ two-weight irreducible cyclic code over $\mathbb{F}_{16}$ whose Hamming weight enumerator is given by

$$1+61680T^{240}+3855T^{256} \; .$$

\noindent
In addition, $\CLI_N$ is an MDS symbol-pair code whose symbol-pair Hamming weight enumerator is invariant and given by

$$1+30840T^{255}+3855T^{256}+30840T^{257} \;.$$
\end{example}

\begin{remark}\label{rmone-weight} 
All numerical examples were verified using C programs. 
\end{remark}

\section{The symbol-pair Hamming weight distributions for non-semiprimitive irreducible cyclic codes}\label{secseis}

The following theorem gives the symbol-pair Hamming weight of any codeword in the irreducible cyclic code $\CLI_N$ in terms of the generalized cyclotomic numbers and the Gaussian periods.

\begin{theorem}\label{sympair}
\cite[Theorem 3.3]{Maouche} Let $N$ and $n$ be positive integers such that $Nn = q^r - 1$, and let $u = \gcd(\Delta, N) \neq \Delta$. Let $a \in \mathcal{C}_i^{(u, q^r)}$ for some $0 \leq i < u$. Then the symbol-pair Hamming weight of the codeword $\mathbf{c}_{N}(a)$, given in Definition~\ref{defcero}, is 

$$w_2(\mathbf{c}_{N}(a))=n-\frac{n}{q^2}-\frac{u(q-1)}{Nq^2}\left(2\eta_i^{(u,q^r)}+\displaystyle\sum_{j=0}^{u-1}(i,N)^{(u,\Delta,q^r)}\eta_{i+j}^{(u,q^r)}\right)\;,$$

\noindent
where the indices of Gaussian periods are taken modulo $u$.
\end{theorem}

By Lemma \ref{lemacero}, the generalized cyclotomic numbers, $(i,N)^{(u,\Delta,q^r)}$, are basically the values of $\mu_{(i)}(2)$, and since the latter are not invariant in general, it is important to keep in mind that the symbol-pair Hamming weight distributions given by Theorem \ref{sympair} will not be invariant in general either. To see this, let $q=5$, $r=4$, $N=3$, $u=\gcd(\Delta,N)=3$, and consider \cite[Example 3.7]{Maouche}. Thus note that if $\mathbb{F}_{5^4}=\mathbb{F}_5(\gamma)$ with $\gamma^4+\gamma^2+2\gamma+2=0$, then $(0,N)^{(u,\Delta,q^r)}=(2,N)^{(u,\Delta,q^r)}=2$ and $(1,N)^{(u,\Delta,q^r)}=0$. Therefore, by Theorem \ref{sympair}, the symbol-pair Hamming weight distributions is

$$1+208\left[T^{192}+T^{200}+T^{208}\right]\;.$$

\noindent
However if $\mathbb{F}_{5^4}=\mathbb{F}_5(\gamma)$ with $\gamma^4+\gamma^2+2\gamma+3=0$, then $(0,N)^{(u,\Delta,q^r)}=(1,N)^{(u,\Delta,q^r)}=1$ and $(2,N)^{(u,\Delta,q^r)}=2$. Therefore, by Theorem \ref{sympair}, the symbol-pair Hamming weight distributions is now

$$1+208\left[T^{196}+T^{200}+T^{204}\right]\;.$$

Now, by combining Theorem~\ref{sympair}, Lemma~\ref{lemacero}, and our main assumption, we can determine, up to Gaussian periods, the symbol-pair Hamming weight distributions of some irreducible cyclic codes.
 
\begin{theorem}\label{nonsemiwd}
Let $N$ and $n$ be as before and suppose that $u=\gcd(\Delta,N)=\frac{q^{R}-1}{q-1}$. Let $\cal I$, $\Omega$, and $m$ be as in Theorem \ref{conj}. Let $a \in \mathcal{C}_i^{(u, q^r)}$ for some $0 \leq i < u$. Then the symbol-pair Hamming weight of the codeword $\mathbf{c}_{N}(a)$, given in Definition~\ref{defcero}, is 

\begin{equation}\label{equltima}
w_2(\mathbf{c}_{N}(a))=n-\frac{n}{q^2}-\frac{2u(q-1)}{Nq^2}\displaystyle\sum_{j\in\Omega}\eta_{i+j}^{(u,q^r)}\;,
\end{equation}

\noindent
if $q$ is odd, and

$$w_2(\mathbf{c}_{N}(a))=n-\frac{n}{q^2}-\frac{u(q-1)}{Nq^2}\left(2\displaystyle\sum_{j\in\Omega}\eta_{i+j}^{(u,q^r)}+\eta_{i+m}^{(u,q^r)}\right)\;,$$

\noindent
if $q$ is even. Therefore if we denote $W_i^{(2)}:=w_2(\mathbf{c}_{N}(a))$ for any $a \in \mathcal{C}_i^{(u, q^r)}$, then $\CLI_N$ is an $[n,r]$ irreducible cyclic code over $\mathbb{F}_q$ whose symbol-pair Hamming weight enumerator is

$$1+\frac{q^r-1}{u}\sum_{i=0}^{u-1}T^{W_i^{(2)}}\;.$$ 
\end{theorem}

\begin{proof}
By the main assumption, $N = uy$ for some odd divisor $y$ of $q - 1$. Let $d = \Ord_n(q)$. Since $n \mid q^r - 1$, it follows that $d \mid 2R$ (recall that $r = 2R$). If $d \leq R$, then

$$n = \frac{q^r - 1}{N} = (q^R + 1)\frac{q - 1}{y} > q^R - 1 \geq q^d - 1,$$

\noindent
so $n \nmid (q^d - 1)$, contradicting the definition of $d$. Hence $d > R$, and since $d \mid 2R$, we obtain $\Ord_n(q) = 2R = r$. Consequently, $\CLI_N$ is an $[n,r]$ irreducible cyclic code over $\mathbb{F}_q$.
 
By Theorem \ref{sympair},

$$w_2(\mathbf{c}_{N}(a))=n-\frac{n}{q^2}-\frac{u(q-1)}{Nq^2}\left(2\eta_i^{(u,q^r)}+\displaystyle\sum_{j=0}^{u-1}(j,N)^{(u,\Delta,q^r)}\eta_{i+j}^{(u,q^r)}\right)\;,$$

\noindent
and by Lemma~\ref{lemacero}, 

$$w_2(\mathbf{c}_{N}(a))=n-\frac{n}{q^2}-\frac{u(q-1)}{Nq^2}\left(2\eta_i^{(u,q^r)}+(\mu_{(0)}(2)-2)\eta_i^{(u,q^r)}+\displaystyle\sum_{j=1}^{u-1}\mu_{(j)}(2)\eta_{i+j}^{(u,q^r)}\right)\;.$$

\noindent
Thus, by Theorem \ref{conj} and since $\mu_{(0)}(2)=2$, we have

$$w_2(\mathbf{c}_{N}(a))=n-\frac{n}{q^2}-\frac{2u(q-1)}{Nq^2}\displaystyle\sum_{j\in\Omega}\eta_{i+j}^{(u,q^r)}\;,$$

\noindent
if $q$ is odd and

$$w_2(\mathbf{c}_{N}(a))=n-\frac{n}{q^2}-\frac{u(q-1)}{Nq^2}\left(2\displaystyle\sum_{j\in\Omega}\eta_{i+j}^{(u,q^r)}+\eta_{i+m}^{(u,q^r)}\right)\;,$$

\noindent
if $q$ is even.

Finally, the last part follows from the fact that $|{\cal C}_i^{(u,q^r)}|=\frac{q^r-1}{u}$.
\end{proof}

\begin{example}\label{ejemcuatro} 
Let $q=3$, $N=13$, $r=6$, and $\mathbb{F}_{3^6}=\mathbb{F}_3(\gamma)$ with $\gamma^6+\gamma+2=0$. Then by Example \ref{ejemuno} {\rm (C)} $u=N=13$, $n=\frac{q^r-1}{N}=56$, and $\Omega=\{0,4\}$. Furthermore, with the help of a computer, we get:


$$\eta_{i}^{(u,q^r)}=\left\{ \begin{array}{cl}
		\;-7\; & \mbox{ if $i \in \{1,3,4,9,10,12\}$}\;, \\
		\;2\; & \mbox{ if $i \in \{0,7,8,11\}$}\;, \\
		\;11\; & \mbox{ if $i \in \{2,5,6\}$}\;,
			\end{array}
\right .$$

\noindent
which implies that

$$\sum_{j\in\Omega}\eta_{i+j}^{(u,q^r)}=\left\{ \begin{array}{cl}
		\;-14\; & \mbox{ if $i \in \{10,12\}$}\;, \\
		\;-5\; & \mbox{ if $i \in \{0,3,4,8,9\}$}\;, \\
		\;4\; & \mbox{ if $i \in \{1,5,6,7\}$}\;, \\
		\;13\; & \mbox{ if $i=11$}\;, \\
		\;22\; & \mbox{ if $i=2$}\;.
			\end{array}
\right .$$

\noindent
Therefore, by \eqref{equltima}, $\CLI_N$ is an $[56,6]$ irreducible cyclic code over $\mathbb{F}_3$ whose symbol-pair Hamming weight enumerator is


$$1+56T^{40}+56T^{44}+224T^{48}+280T^{52}+112T^{56}\;.$$

\end{example}

\begin{remark}\label{rmultimo} 
In general, the Gaussian periods $\eta_{i}^{(u,q^r)}$ take complex values that are neither invariant nor necessarily integers.
\end{remark}
 
\section{Concluding remarks}\label{conclusiones}

In this study, we address the problem of determining the symbol-pair Hamming weight distribution of some irreducible cyclic codes. To do so, we use the function $\mu_{(i)}(b)$, introduced in \cite{Vega3}, for the case when $b=2$. More specifically, in Theorem \ref{conj}, we showed that under the main assumption $u=\gcd(\Delta,N)=\frac{q^{R}-1}{q-1}$, the value distribution of the associated function $\mu_{(i)}(2)$ for the irreducible cyclic code $\CLI_N$ of length $n = \frac{q^{2R} - 1}{N}$ becomes invariant and admits a particularly simple expression, given in \eqref{eqDV}. Then, in Theorem \ref{teomio2}, we focus on the family of two-weight semiprimitive irreducible cyclic codes satisfying the main assumption ($R=2$ and $u=\gcd(\Delta,N)=q+1$), and apply this invariance together with Theorem \ref{teomio1} to show that the symbol-pair Hamming weight distributions of these codes are invariant and admit a specific, simple algebraic expression. As an even more interesting result, we show in Theorem \ref{teomio3} that the codes from Theorem \ref{teomio2} contain a family of two-weight irreducible cyclic codes that are symbol-pair MDS. Finally, up to Gaussian periods, Theorem \ref{nonsemiwd} provides an alternative method for determining the symbol-pair weight distributions of irreducible cyclic codes outside the family of two-weight semiprimitive irreducible codes whose value distribution of $\mu_{(i)}(2)$ is invariant.

Not all irreducible cyclic codes that satisfy our main assumption ($u=\gcd(\Delta,N)=\frac{q^{R}-1}{q-1}$) are two-weight semiprimitive irreducible cyclic codes, nor are all two-weight semiprimitive irreducible cyclic codes included under this assumption. For example, if $q=3$, $R=3$, and $N=\frac{q^R-1}{q-1}=q^2+q+1=13$, then $\CLI_N$ is not a two-weight semiprimitive irreducible cyclic code (in fact, $\CLI_N$ is a three-weight irreducible cyclic code). Moreover, as can be seen from Example \ref{ejemuno} {\rm (C)}, the value distribution of $\mu_{(i)}(2)$ associated with $\CLI_N$ is obtained using \eqref{eqDV}. In this case, as shown in Example \ref{ejemcuatro}, we can apply Theorem \ref{nonsemiwd} to determine the symbol-pair weight distribution of $\CLI_N$. However, it is important to note that such a theorem does not guarantee the invariance of their distributions. In fact, it is not difficult to verify that the symbol-pair Hamming weight distribution of Example \ref{ejemcuatro} is invariant. Therefore, as future work, we believe it would be interesting to determine whether the symbol-pair Hamming weight distributions in Theorem \ref{nonsemiwd} are invariant.

\bibliographystyle{IEEE}
\bibliography{refs}

\end{document}